\pdfoutput=1  %
\PassOptionsToPackage{table}{xcolor}  %
\PassOptionsToPackage{hyphens}{url}
\documentclass[sigconf,nonacm]{acmart}
\newif\ifarxiv \arxivtrue  %
\usepackage{algorithmicx}
\usepackage{algpseudocode}
\usepackage{graphicx}
\usepackage{float}
\usepackage{flafter}  %
\usepackage{booktabs}
\usepackage{placeins}  %
\usepackage{textcomp}
\usepackage{fancyhdr}
\usepackage{multirow}
\usepackage{hyperref}
\usepackage{algorithm}
\usepackage{balance}
\usepackage[most]{tcolorbox}
\usepackage{listings}
\definecolor{lstkw}{RGB}{0,0,140}
\definecolor{lstcomment}{RGB}{0,110,0}
\definecolor{lststr}{RGB}{160,30,30}
\definecolor{lstnew}{RGB}{180,0,90}
\definecolor{lstbg}{RGB}{246,246,246}
\graphicspath{{figures/}{diagrams/}}

\newtcolorbox{takeawaybox}{
    colback=gray!8,
    colframe=black,
    boxrule=0.8pt,
    left=6pt, right=6pt, top=4pt, bottom=4pt,
    arc=1pt,
    boxsep=2pt,
    fontupper=\small
}

\definecolor{stepmarker}{HTML}{FFB000}
\newcommand*{\circled}[1]{\tikz[baseline=(c.base)]\node[circle, fill=stepmarker, draw=black, line width=0.4pt, text=black, inner sep=0.5pt, minimum size=1.1em, font=\scriptsize\bfseries] (c) {#1};}

\title[Latency Tolerant Integration of High-Bandwidth Flash]{Latency Tolerant Integration of High-Bandwidth Flash for Capacity-Intensive LLM Inference on a Single GPU}

\author{Hakam Atassi}
\affiliation{%
  \institution{University of Oxford}
  \city{Oxford}
  \country{United Kingdom}}
\email{hakam.atassi@eng.ox.ac.uk}

\author{Noa Zilberman}
\affiliation{%
  \institution{University of Oxford}
  \city{Oxford}
  \country{United Kingdom}}
\email{noa.zilberman@eng.ox.ac.uk}

\author{Amro Awad}
\affiliation{%
  \institution{University of Oxford}
  \city{Oxford}
  \country{United Kingdom}}
\email{amro.awad@eng.ox.ac.uk}

\begin{document}
\begin{abstract}
Large Language Models (LLMs) have outgrown the memory of the GPUs that serve them, with recent Mixture-of-Experts (MoE) models requiring up to 5.8$\times$ the memory capacity of state-of-the-art GPUs. While High-Bandwidth Flash (HBF) closes this gap through 16$\times$ the density of High-Bandwidth Memory (HBM), it does so at 100-1000$\times$ higher read latency and lower bandwidth. Prior work hides this latency through prefetching, but the GPU's cores remain exposed to HBF and thus are bound by its reduced bandwidth. To this end, we propose HBFetch, a heterogeneous memory architecture that stores the experts of an MoE model in HBF, keeps write-heavy data (e.g., the key-value cache) in HBM and migrates the experts selected by each layer to HBM shortly before their use. As a result, the GPU's cores read exclusively from HBM, providing the capacity of HBF at the bandwidth and latency of HBM. HBFetch relies on the insight that MoE decoder layers leave sufficient HBM bandwidth idle to migrate the experts of the next layer while the current layer executes. To leverage this idle bandwidth, HBFetch introduces two key mechanisms: copy lists, which allow data-dependent migrations to be triggered by the GPU (i.e., without involving the host) while sustaining the full bandwidth of HBF, and interference-aware memory scheduling, which minimizes the interference of migration writes with the memory requests of the GPU's cores. HBFetch therefore enables a single GPU to serve up to 5.8$\times$ larger models at 15 to 52 tokens per second, improving decode throughput by a geometric mean of 1.21$\times$ over back-end prefetching, 1.17$\times$ over a naive copy engine and 7.96$\times$ over expert offloading over PCIe.
\end{abstract}

\maketitle

\section{Introduction} \label{sec:intro}

\begin{table}[t]
    \centering
    \footnotesize
    \setlength{\tabcolsep}{4pt}
    \caption{Model footprint versus GPU capacity.}
    \label{tab:model_capacity}
    \begin{tabular}{@{}lcccccc@{}}
        \toprule
        \textbf{Model} & \textbf{Params} & \textbf{Prec.} & \textbf{Max} & \textbf{Weights} & \textbf{H200}~\cite{H200} & \textbf{B300}~\cite{B300} \\
                       &                 &                & \textbf{ctx} & \textbf{+ KV}    & (131~GiB)                 & (268~GiB)                 \\
        \midrule
        MiniMax-M2.5~\cite{Minimax} & 230B & FP8  & 192K & 261~GiB & 2.0$\times$ & 1.0$\times$ \\
        GLM-4.7~\cite{glm47}        & 355B & BF16 & 198K & 739~GiB & 5.6$\times$ & 2.8$\times$ \\
        Qwen3.5-397B~\cite{Qwen}    & 397B & BF16 & 256K & 759~GiB & 5.8$\times$ & 2.8$\times$ \\
        \bottomrule
    \end{tabular}
\end{table}

Large Language Models (LLMs) have become the core component of many modern workloads~\cite{Zhao2026}, a growing number of which rely on on-premises deployments to maintain latency, security and data-sovereignty guarantees~\cite{friha2024llmei}. However, the models leading today's multi-step reasoning benchmarks commonly span hundreds to thousands of gigabytes~\cite{artificialanalysis2026openweights}. Due to the limited arithmetic intensity of LLM inference, the execution of these workloads is constrained by the rate at which model parameters are streamed from memory~\cite{mind_the_memory_gap}, placing substantial demands on the memory systems of GPUs~\cite{limnal}. To meet these capacity and bandwidth demands, modern accelerators rely on High-Bandwidth Memory (HBM), which provides 131~GiB to 268~GiB of capacity at 4.8~TB/s to 8~TB/s of bandwidth per GPU~\cite{H200, B300}. Nonetheless, Mixture-of-Experts (MoE) models exceed the capacity of a single GPU, with their weights and key-value (KV) cache demanding up to 5.8$\times$ the HBM capacity of state-of-the-art GPUs (Table~\ref{tab:model_capacity}). As a result, these models are typically either distributed across multiple GPUs at a cost that puts on-premises deployment out of reach~\cite{dgx_h100_price}, or offloaded to host memory over PCIe~\cite{moe_infinity, adapmoe, pregated_moe, moeapex, flexgen, sglang}, whose constrained bandwidth significantly impacts performance.

Unfortunately, this memory gap is unlikely to close naturally. While the parameter count of large Transformer models has grown by 410$\times$ every two years~\cite{gholami2024memorywall, scaling, chinchilla}, with many models already exceeding the capacity of a single GPU even at reduced precision~\cite{AWQ, GPTQ, Minimax}, the memory capacity of AI accelerators has grown by only 2$\times$ over the same period~\cite{gholami2024memorywall}. This is largely a result of the yield, power and manufacturability challenges of taller HBM stacks~\cite{glo_HBM_scaling} and the limited shoreline of the GPU die, which prevents the integration of additional stacks~\cite{semianalysis_hbm_roadmap}.

Recent work from industry and academia targets this gap through High-Bandwidth Flash (HBF), an emerging memory technology that stacks 3D NAND flash dies in the same form factor as HBM, providing up to 16$\times$ greater capacity per stack~\cite{sandisk_HBF, H3, FLINT}. In theory, integrating HBF into interposer-based edge accelerators~\cite{amd_fury_r9, HyPAIC} would provide sufficient capacity and bandwidth to efficiently execute leading LLMs on-premises. However, HBF reads incur microsecond-scale latencies that are orders of magnitude greater than that of HBM~\cite{H3, reducing_SSD}, while the recently published HBF specification places two of its three speed grades below the bandwidth of its competing HBM generation~\cite{OCP_HBF_spec, kaist_hbm_roadmap}. While conventional wisdom postulates that GPUs tolerate long memory latency more effectively than CPUs~\cite{volkov2016understanding}, recent work shows that the latency of HBF causes significant slowdowns due to data (read-after-write) hazards~\cite{CAL}. Therefore, effectively integrating HBF first requires hiding its latency, which prior work approaches in one of two ways: \textit{front-end prefetching}, which relies on the GPU's streaming multiprocessors (SMs) to copy data from HBF to higher-performing memory, such as shared memory (SMEM) or the L2 cache, and \textit{back-end prefetching}, which stages data within the HBF stack without involving the SMs.

Front-end prefetching approaches, such as those of FlashAttention-3~\cite{FA3}, CUTLASS~\cite{CUTLASS} and Triton~\cite{Triton}, rely on warp specialization~\cite{CudaDMA}, in which producer warps issue asynchronous Tensor Memory Accelerator (TMA)~\cite{choquette2023hopper} copies to stage tiles in SMEM ahead of their use by consumer warps. However, since every outstanding request issued by the SMs, including TMA copies, occupies an entry in expensive memory tracking structures, i.e., Miss Status Holding Registers (MSHRs)~\cite{MSHR}, until its data returns, the GPU is unable to track sufficient requests in flight to cover HBF's multi-microsecond latency, resulting in a stock H200 sustaining only 0.32$\times$ the bandwidth it achieves under DRAM-like latency (Section~\ref{sec:motivation}).

In contrast, back-end prefetching approaches~\cite{H3, FLINT} extend staging beyond the GPU chip. While this effectively hides HBF's latency without enlarging such tracking structures, it exposes a second limitation: bandwidth. Since HBF is expected to sustain lower bandwidth than HBM, configurations that rely on HBF to store the majority of the model stream most of its parameters from lower-bandwidth devices, negatively impacting performance relative to an all-HBM GPU. Moreover, as we show in Section~\ref{sec:motivation}, replacing four of six HBF stacks with HBM counter-intuitively \textit{reduces} decode throughput by 2.74$\times$ to 3.23$\times$, despite raising peak bandwidth by 1.57$\times$, since each added HBM stack concentrates the majority of the model's footprint on fewer HBF stacks.

While front-end and back-end prefetching rely on different techniques, neither is able to hide HBF latency and sustain high effective bandwidth. To this end, we propose \textit{middle-end migration}, which migrates the experts of each layer from HBF to HBM shortly before their use, providing the capacity of HBF at the bandwidth and latency of HBM. In particular, we find that LLM decoder layers leave sufficient HBM bandwidth idle to migrate the experts of the next layer while the current layer executes (Section~\ref{sec:motivation}). Since HBM only serves as a temporary buffer for migrated experts, the majority of its capacity remains free for write-heavy data structures, such as the KV cache (Section~\ref{sec:design_memory}). However, existing migration mechanisms are unable to exploit this idle bandwidth effectively. Since the experts of each layer are selected on the GPU at runtime, while copies within the GPU are programmed by the host, each migration either incurs a host round trip of 19~$\mu$s to 44~$\mu$s, which delays the start of each migration, or is performed by copy kernels, which inherit the MSHR limitations of front-end prefetching. Moreover, in either case, migration interferes with the memory requests of the SMs, only marginally hiding the cost of data movement despite the theoretically sufficient idle bandwidth (Section~\ref{sec:eval_results}).

We therefore propose HBFetch, a heterogeneous memory architecture that migrates the experts selected at runtime from HBF to HBM entirely on the GPU, while minimizing the interference of migration with the executing layer. Namely, our insight is that by relying on existing CUDA stream synchronization mechanisms (Section~\ref{sec:bg_submission}), we are able to issue expert migrations as part of the ongoing compute graph, serializing only at moments of data dependence. As a result, each migration begins as soon as the kernel that produces its inputs (i.e., the router) completes, eliminating the host round trip of existing copy engines (CEs). Moreover, each migration is performed by a dedicated \textit{Migration Engine}, consuming neither the compute resources nor the MSHRs of the SMs. Finally, since a common scheduling policy across both request streams causes migration writes to disrupt the row locality of SM reads and force frequent read-write turnarounds, HBFetch isolates the two and adopts an interference-aware scheduling policy that minimizes the cost of migration, while maintaining the memory performance observed by the SMs.

We evaluate HBFetch on a simulated H200 with four HBM and two HBF stacks. Across three MoE models, HBFetch improves decode throughput by a geometric mean of 1.21$\times$ over back-end prefetching, 1.17$\times$ over a naive copy engine and 7.96$\times$ over expert offloading over PCIe. As a result, HBFetch enables a single GPU to serve models that require up to a tested 5.8$\times$ the HBM capacity of an H200, at allowable contexts of up to 256K tokens. In summary, this work makes the following contributions:

\begin{itemize}
    \item We show that front-end prefetching is bound by the GPU's MSHRs and back-end prefetching by the bandwidth of HBF, with the latter counter-intuitively \textit{losing} throughput as HBF stacks are replaced with HBM (Section~\ref{sec:motivation}).
    \item We propose HBFetch, a heterogeneous memory architecture that leverages idle HBM bandwidth to perform host-free and interference-aware \textit{middle-end migration}, improving decode throughput by a geometric mean of 1.21$\times$ over back-end prefetching and 1.17$\times$ over a naive copy engine (Sections~\ref{sec:design} and~\ref{sec:evaluation}).
    \item We demonstrate that, by eliminating SM access to HBF, a migration engine sustains the bandwidth of HBF with a directly indexed SRAM of only 8~KiB, in place of the 107K MSHR entries otherwise required (Section~\ref{sec:design_engine}).
\end{itemize}

\section{Background} \label{sec:background}

\subsection{MoE Inference} \label{sec:bg_moe}

Modern LLMs adopt MoE architectures~\cite{shazeer2017moe} in which a router selects $K$ of the $N$ experts in each decoder layer for every user at runtime. Since $K$ ranges from 8 to 10 while $N$ ranges from 160 to 256~\cite{Minimax, glm47, Qwen}, each token activates at most 5\% of a layer's experts, despite the fact that these experts constitute over 95\% of a model's capacity. In order to fit large models on memory-constrained GPUs, prior work exploits this sparsity by offloading experts to host memory and migrating only the activated experts over PCIe~\cite{moe_infinity, mixtral_offloading}, at a cost to performance due to PCIe's comparatively limited bandwidth. While the experts of a layer are unknown until its \textit{router} executes, residual connections induce high similarity between the inputs of consecutive layers, enabling the next layer's experts to be predicted by applying its router to the current layer's input~\cite{pregated_moe, adapmoe}.

\subsection{High-Bandwidth Memory \& Flash} \label{sec:bg_hbf}

Many modern GPUs rely on HBM, which vertically stacks 8 to 16 DRAM dies using thousands of Through-Silicon Vias (TSVs) and $\mu$bumps, providing high bandwidth over a 1024-bit to 2048-bit bus routed through a silicon interposer~\cite{Demystifying_HBM, HBM4_jedec}. Whereas HBM stacks DRAM, HBF stacks 3D NAND flash dies in the same form factor, providing 512~GiB to 1~TiB per stack, or up to 16$\times$ the capacity of an HBM stack~\cite{sandisk_HBF, H3, FLINT}. However, since flash reads sense pages through long, high-capacitance bitlines, often over multiple sensing iterations due to read-retry or multi-level cell (MLC) schemes, HBF incurs a read latency ($t_{\text{R}}$) of 3~$\mu$s to 100~$\mu$s~\cite{H3, reducing_SSD}, with commodity SLC NAND flash incurring 20~$\mu$s~\cite{H3}, in contrast to the tens of nanoseconds of DRAM. To compensate, each flash die is divided into independent arrays, or \textit{planes}, each of which returns one page per $t_{\text{R}}$, enabling manufacturers to scale bandwidth by increasing the number of planes per die. Unfortunately, since each plane requires its own sensing and buffering circuitry, the number of planes per die is bound by area and design complexity~\cite{HBF_son}. As a result, the recently published HBF specification places two of its three speed grades below the bandwidth of its competing HBM generation~\cite{OCP_HBF_spec, kaist_hbm_roadmap}, with recent work similarly evaluating HBF at reduced bandwidths~\cite{HBF_son, H3}. We therefore assume a $t_{\text{R}}$ of 4~$\mu$s~\cite{HBF_son, FLINT} and the middle speed grade, such that each HBF stack provides 0.43~TB/s, roughly half that of the 0.8~TB/s HBM3e stacks of an H200~\cite{H200}.

Moreover, programming a flash page incurs a latency ($t_{\text{PROG}}$) of hundreds of microseconds~\cite{rethinking_ssd}, while each cell tolerates only a few thousand program/erase cycles before its data becomes unrecoverable~\cite{flash_error_characterization}. As a result, HBF is poorly suited to write-intensive data structures such as the KV cache and, as in prior work~\cite{H3, FLINT}, is limited to read-only data such as model weights.

\subsection{Memory Request Tracking \& Scheduling} \label{sec:bg_memory}

SMs issue memory requests in 32~B chunks (sectors) that are first routed to a private, non-coherent L1 cache and, upon a miss, to the shared L2 cache slice that owns the corresponding block~\cite{accelsim}. In order to support the lockup-free operation of high-performance caches, MSHRs are necessary to handle asynchronous and out-of-order responses from DRAM. Moreover, to avoid traffic amplification due to subsequent requests to the same address, MSHRs rely on content-addressable memories (CAMs) that are searched on every cache miss. For instance, our H200 model implements a 512-entry MSHR per L1 cache and a 384-entry MSHR per L2 slice~\cite{accelsim}. Once this structure is saturated, however, the cache is \textit{locked up}~\cite{MSHR}, wherein it is unable to accept further requests until outstanding reads from memory resolve.

Beyond the caches, the performance of the GPU's memory subsystem depends heavily on how its requests are scheduled. DRAM is organized as a series of \textit{banks}, each of which serves requests from a \textit{row buffer}~\cite{jacob2007memory}. Since \textit{opening} a row incurs a significantly higher latency than subsequent reads, FR-FCFS\footnote{First-Ready, First-Come, First-Serve}~\cite{rixner2000memory} memory controllers aim to minimize the number of row opens by batching requests to shared rows. Similarly, since reads and writes share the data bus of a channel, each switch between the two incurs a turnaround delay~\cite{jacob2007memory}. As a result, a memory channel is most efficient under traffic with high row locality and few read-write transitions, as is the case for the sequential, read-dominated traffic of LLM inference.

\begin{figure}[t]
    \centering
    \includegraphics[width=\columnwidth]{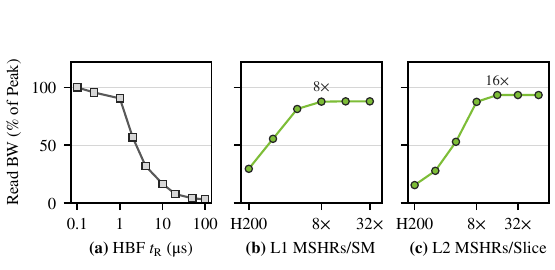}
    \caption{Read bandwidth of an all-HBF GPU versus (a) $t_{\text{R}}$, (b) L1 MSHRs and (c) L2 MSHRs.}
    \label{fig:mshr_bw}
\end{figure}

\subsection{GPU Work Submission \& Synchronization} \label{sec:bg_submission}

\begin{figure}[t]
\centering
\begin{minipage}[t]{0.49\columnwidth}
\begin{lstlisting}[xleftmargin=1.2em, framexleftmargin=1.2em]
push(OFFSET_IN,   src)
push(OFFSET_OUT,  dst)
push(LINE_LENGTH, bytes)
push(SEMAPHORE,   sem)
push(SEM_PAYLOAD, payload)
push(LAUNCH_DMA,  flags)
\end{lstlisting}
\centering\footnotesize (a) Copy engine
\end{minipage}\hfill
\begin{minipage}[t]{0.49\columnwidth}
\begin{lstlisting}[xleftmargin=1.2em, framexleftmargin=1.2em]
push(LIST_ADDR,   list)
push(SEMAPHORE,   sem)
push(SEM_PAYLOAD, payload)
push(LAUNCH_LIST)
\end{lstlisting}
\centering\footnotesize (b) HBFetch
\end{minipage}
\captionof{lstlisting}{Methods of (a) a copy engine copy and (b) an HBFetch Migration Engine.}
    \vspace{-6pt}

\label{lst:methods}
\end{figure}

The execution of work on a GPU is orchestrated by its driver through \textit{channels}, where each channel is a queue of commands, held in a \textit{pushbuffer}, that execute in order, while CUDA \textit{streams} are mapped onto separate channels that the GPU schedules independently~\cite{bakita2024demystifying}. To launch a kernel, the driver queues its commands in the pushbuffer of a channel, which resides in host memory, then rings a memory mapped doorbell on the GPU~\cite{nvidia_open_gpu_kernel_modules}. The GPU's \textit{host interface} then fetches the contents of the pushbuffer through its pushbuffer DMA (PBDMA) units~\cite{nvidia_open_gpu_kernel_modules} and schedules each command to its corresponding \textit{engine} (e.g., compute engines, codec engines or copy engines), after which execution begins. Each high-level operation is encoded as a sequence of \textit{methods}, with each method providing a series of possible parameters~\cite{nvidia_open_gpu_kernel_modules}. Listing~\ref{lst:methods}(a) demonstrates the method calls for programming the copy engine of a Hopper GPU~\cite{nvidia_open_gpu_kernel_modules}. To order work across channels, GPUs rely on \textit{semaphores}, where the host interface suspends a dependent channel when it \textit{acquires} a semaphore, and resumes it once an engine \textit{releases} the semaphore by writing its \textit{payload} upon completing a command~\cite{nvidia_open_gpu_kernel_modules}. As a result, work on one engine is able to wait on the completion of work on another without involving the host.

GPUs move data between memory devices through \textit{copy engines}, which are DMA units that reside alongside the GPU's compute/graphics engine and connect to its memory through the GPU's internal crossbar~\cite{bakita2024demystifying}. As shown in Listing~\ref{lst:methods}(a), the source, destination, size, semaphore and payload of a copy are each set by a method that the driver writes into the pushbuffer. Since the SMs provide no mechanism to modify these values at runtime~\cite{ark}, copying data whose addresses are computed by a kernel requires a host round trip, in which the driver waits for the kernel to complete and reads back its output before enqueuing the copy.

\section{Motivation} \label{sec:motivation}

\begin{figure}[t]
    \centering
    \includegraphics[width=\columnwidth]{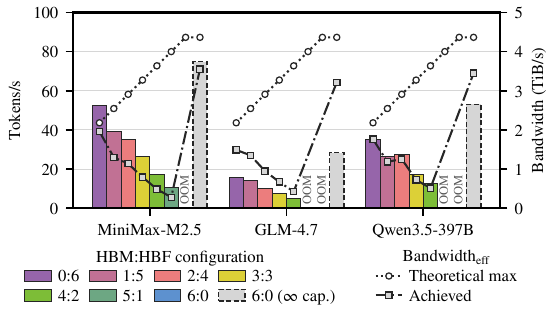}

    \caption{Decode throughput (bars) and effective bandwidth (lines) across HBM:HBF configurations under capacity-proportional page allocation.}
    \label{fig:hbm_hbf_split}
\end{figure}

\subsection{Front-End Prefetching}

Since every outstanding load or TMA copy issued by the SMs occupies an MSHR until its data returns (Section~\ref{sec:bg_memory}), sustaining the bandwidth of HBF requires sufficient MSHRs to cover its bandwidth-delay product~\cite{vemmou2026moria}, i.e., the data that it delivers within one $t_{\text{R}}$. To quantify this limitation, we simulate an all-HBF H200 executing a read-intensive STREAM benchmark at a fixed peak bandwidth of 0.43~TB/s per stack. Figure~\ref{fig:mshr_bw}(a) sweeps the read latency of HBF, establishing that the GPU is unable to sustain this bandwidth as read latency grows, sustaining at a $t_{\text{R}}$ of 4~$\mu$s only 0.32$\times$ the bandwidth it achieves at 0.1~$\mu$s. While a natural solution is to enlarge the MSHR count, Figures~\ref{fig:mshr_bw}(b) and~\ref{fig:mshr_bw}(c), which fix $t_{\text{R}}$ at 4~$\mu$s, establish that sustaining the bandwidth of HBF requires 8$\times$ the L1 and 16$\times$ the L2 MSHR entries of an H200. Since MSHRs are typically implemented as CAM structures that are searched in parallel on every miss~\cite{MSHR}, expanding them to this extent incurs significant area and energy overheads~\cite{vemmou2026moria}. While prior work explores alternative approaches to implementing enlarged MSHRs~\cite{asiatici2021moms, xu2024micache}, they rely on the reuse of structures such as the L2 cache, which introduces complex trade-offs between cache capacity and achievable bandwidth. Therefore, we find front-end approaches are unable to sustain HBF bandwidth without impractical changes to the GPU's memory pipeline.

\begin{figure}[t]
    \centering
    \includegraphics[width=\columnwidth]{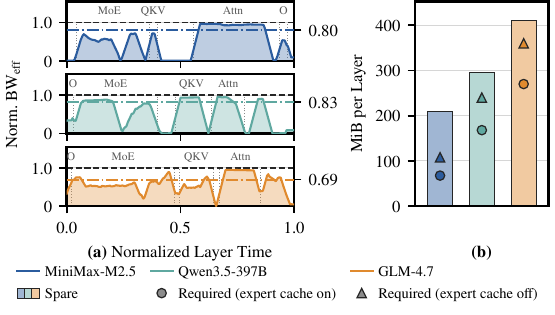}
    \caption{HBM bandwidth per layer (a) and spare versus required migration (b).}
    \label{fig:bw_slack}
\end{figure}

\subsection{Back-End Prefetching}

While back-end prefetching mitigates the limitations of front-end approaches by staging data within the HBF stack~\cite{H3, FLINT}, it is instead limited by the lower bandwidth of HBF relative to HBM. Due to the sensitivity of LLM serving to memory bandwidth~\cite{limnal}, such configurations are likely to suffer significantly as a result. While prior work introduces the possibility of combining HBM and HBF on a single GPU~\cite{HBF_son, kaist_hbf_roadmap, sandisk_HBF}, we counter-intuitively find that doing so under a fixed number of memory stacks (i.e., without daisy-chained integration) \textit{worsens} performance. To demonstrate this trade-off, we simulate back-end prefetching across every HBM:HBF configuration of the six stacks of an H200, allocating the pages of each model in proportion to the capacity of each stack. We include the 0:6 configuration only as a reference, since at least one HBM stack must be retained for intermediate data, as in prior work~\cite{HBF_son}. Figure~\ref{fig:hbm_hbf_split} presents the decode throughput of each configuration (bars) alongside its effective bandwidth (lines). As the number of HBM stacks increases from zero to four, decode throughput drops by 2.74$\times$ to 3.23$\times$, despite the peak bandwidth of the GPU rising by 1.57$\times$. This is due to the large discrepancy in capacity between an HBM and an HBF stack, such that each added HBM stack concentrates the majority of the model's footprint on fewer, lower-bandwidth HBF stacks, reducing the effective bandwidth observed by the GPU. While this imbalance can be mitigated through hotness-based page placement~\cite{moe_infinity, moeapex, edgeMoE}, we find that the 81~GiB to 240~GiB of HBM required to balance bandwidth either exceeds the 88~GiB provided by four HBM stacks or limits the context from 349K to only 6K tokens. Therefore, the best realistic configuration of back-end prefetching is 1:5, which achieves the highest geometric mean throughput of any configuration that retains an HBM stack and which we adopt as the baseline of our evaluation (Section~\ref{sec:evaluation}).

\subsection{Middle-End Migration}

Since neither prefetching approach is able to serve the model at the bandwidth of HBM, we propose \textit{middle-end migration}, which migrates the experts of each layer from HBF to HBM shortly before their use. As a result, the SMs access temporarily buffered experts from HBM, increasing the effective bandwidth ($\mathrm{BW}_{\text{eff}}$) of the GPU, despite HBM's comparatively limited capacity. To satisfy the capacity requirements of the models we evaluate (Table~\ref{tab:model_capacity}) while maximizing the number of HBM stacks, and thus the effective bandwidth of the GPU, we assume a 4:2 HBM:HBF configuration, which provides 8.5$\times$ the capacity of a default H200 (swept in Section~\ref{sec:eval_ablations}). To migrate these experts, middle-end migration leverages the HBM bandwidth that the executing layer leaves idle. To measure this, we execute each model on an H200 with the aforementioned 4:2 configuration under the assumption that all requests are served by HBM, recording the bandwidth utilization of its HBM channels over the execution of a single decoder layer (Figure~\ref{fig:bw_slack}(a)). We observe that a decoder layer leaves a significant share of HBM bandwidth idle, since kernels such as normalization and routing transfer little data, while the remaining kernels sustain only 69\% to 83\% of peak bandwidth due to their DRAM access patterns. As a result, the 210~MiB to 411~MiB that can be migrated within a layer is comparable to the 108~MiB to 360~MiB of experts that the next layer accesses (Figure~\ref{fig:bw_slack}(b)). Therefore, the experts of the next layer, which are predicted from the hidden state of the current layer (Section~\ref{sec:design_memory}), can be migrated while the current layer executes, hiding much of their transfer time from the critical path of execution.

\begin{table}[t]
    \centering
    \footnotesize
    \setlength{\tabcolsep}{3pt}
    \renewcommand{\arraystretch}{1.3}
    \setlength{\aboverulesep}{0pt}\setlength{\belowrulesep}{0pt}  %
    \newcommand{\yes}{\textcolor{green!50!black}{$\checkmark$}}
    \newcommand{\no}[1]{\textcolor{red!75!black}{$\boldsymbol{\times}$}\,{\scriptsize #1}}
    \newcommand{\bwhi}{\textcolor{green!50!black}{$\boldsymbol{\uparrow}$}}
    \newcommand{\bwlo}{\textcolor{red!75!black}{$\boldsymbol{\downarrow}$}}
    \newcommand{\na}{\textcolor{black!45}{--}}
    \newcommand{\stack}[2][c]{{\renewcommand{\arraystretch}{1}\begin{tabular}[#1]{@{}c@{}}#2\end{tabular}}}
    \caption{HBF latency-hiding approaches on HBF-HBM GPUs.}
    \label{tab:prior_designs}
    \ifdefined\rowcolor  %
        \def\tabspec{@{}lccc>{\columncolor{black!7}}c}
    \else
        \def\tabspec{@{}lcccc}
    \fi
    \resizebox{\columnwidth}{!}{%
    \expandafter\tabular\expandafter{\tabspec}
        \toprule
                                & \stack[b]{\textbf{Front-End}\\\textbf{Prefetching}} & \stack[b]{\textbf{Back-End}\\\textbf{Prefetching}} & \stack[b]{\textbf{Middle-End}\\\textbf{Migration}} & \stack[b]{\textbf{Middle-End}\\\textbf{Migration}} \\
                                & \cite{CudaDMA,FA3}      & \cite{H3,FLINT}   & CE~\cite{bakita2024demystifying}        & HBFetch (Ours) \\
        \midrule
        Max.\ eff.\ BW          & \bwlo                  & \bwlo             & \bwhi                                     & \bwhi               \\
        \midrule
        \textbf{R1} Latency tol.         & \no{16$\times$ MSHRs}   & \yes              & \yes                                      & \yes                \\
        \textbf{R2} Host-free ctrl.      & \na                     & \na               & \no{host}                                 & \yes                \\
        \textbf{R3} Data-dep.\ copies    & \na                     & \na               & \no{static}                               & \yes                \\
        \textbf{R4} Low interf.          & \na                     & \na               & \no{}                                 & \yes                \\
        \bottomrule
    \endtabular%
    }
\end{table}

\subsection{Limitations of Existing Data Movement Mechanisms}

To perform this migration, GPUs provide two mechanisms for moving data between memory devices: copy engines and copy kernels (Section~\ref{sec:bg_submission}). Unfortunately, neither is able to perform the necessary migration efficiently for three primary reasons. First, since the commands of NVIDIA's copy engines are issued exclusively by the host~\cite{bakita2024demystifying}, while the experts of each layer are selected by the router on the GPU, each migration incurs a host round trip, in which the host waits for the router to complete and reads back its selection before issuing the copies. Implementing this sequence in PyTorch and sampling it 20K times, we find that this round trip, commonly residing on the critical path of execution, takes a median of 25~$\mu$s per layer, ranging from 19~$\mu$s to 44~$\mu$s (Figure~\ref{fig:host_rtt}), with the median equivalent to 3\% to 8\% of the 310~$\mu$s to 721~$\mu$s execution time of a decoder layer. Second, since copy kernels issue the migration from the SMs, they experience the same MSHR limitations as front-end prefetching, while additionally consuming the computational resources of the executing layer. Third, regardless of whether the migration is issued by a copy engine or by copy kernels, since migration requests contend for the same memory channels as the SMs, naive migration interferes with the memory requests of the executing layer, only marginally hiding the cost of data movement despite the theoretically sufficient idle bandwidth (Section~\ref{sec:eval_results}). Therefore, an effective migration mechanism must satisfy four requirements:

\begin{figure}[t]
    \centering
    \includegraphics[width=\columnwidth]{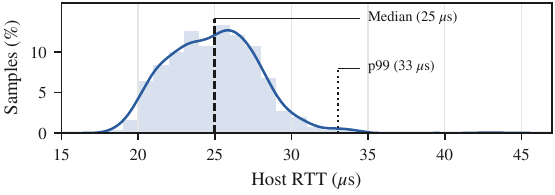}
    \caption{Host round trip latency of data-dependent copies.}
    \label{fig:host_rtt}
\end{figure}

\begin{itemize}
    \item[\textbf{R1}] \textbf{Latency tolerance:} Enable sustaining HBF bandwidth despite its 4~$\mu$s $t_{\text{R}}$, at low hardware cost.
    \item[\textbf{R2}] \textbf{Host-free control:} Enable asynchronous migration while supporting enforced serialization operations.
    \item[\textbf{R3}] \textbf{Data-dependent copies:} Enable the migration of data whose addresses are determined at runtime.
    \item[\textbf{R4}] \textbf{Low interference:} Minimize interference with the memory requests of the executing layer.
\end{itemize}

Table~\ref{tab:prior_designs} summarizes these requirements, establishing that both front-end and back-end approaches are limited to the effective bandwidth of HBF, while CE fails to satisfy R2 to R4. Section~\ref{sec:design} describes how our middle-end migration design meets each requirement.

\begin{figure*}[t]
    \centering
    \includegraphics[width=2.0\columnwidth]{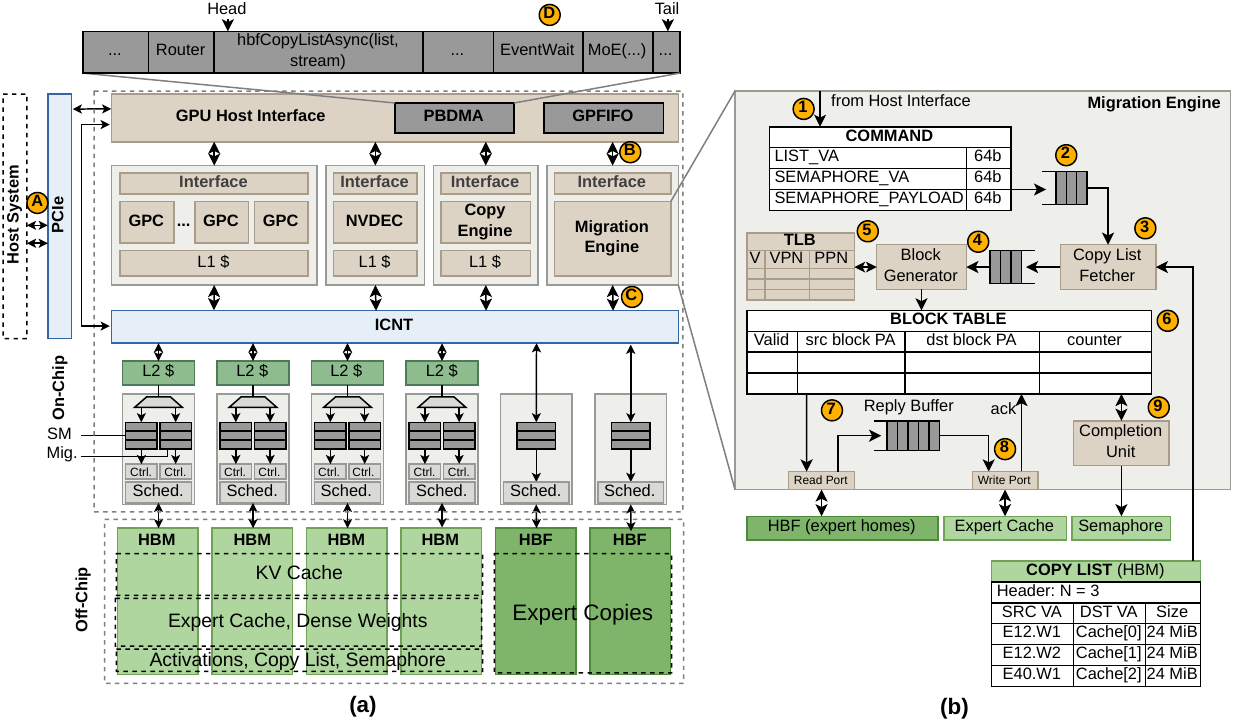}
    \caption{(a) System overview and (b) Migration Engine microarchitecture.}
    \label{fig:design_overview}
\end{figure*}

\section{Design} \label{sec:design}

\subsection{Overview} \label{sec:design_overview}

As described in Section~\ref{sec:bg_submission}, NVIDIA CEs are programmed by the host through methods that carry the \textit{descriptor} of each copy (i.e., its source, destination and size) as immediate values, which are unknown until the router of each layer executes (Section~\ref{sec:motivation}). HBFetch therefore introduces a simple abstraction, the \textit{copy list}, decoupling the scheduling of a migration's methods from the resolution of its descriptors. Namely, the methods of an HBFetch migration (Listing~\ref{lst:methods}(b)) carry only the address of a copy list in HBM, into which a kernel writes the descriptor of each expert to be migrated once the experts of the layer are selected. As a result, the host is able to queue all migrations in advance, while the executing kernels dynamically resolve their descriptors at runtime. The GPU's host interface then relies on existing semaphores (Section~\ref{sec:bg_submission}) to trigger each migration once its descriptors are written, eliminating the host round trip.

Figure~\ref{fig:design_overview} presents an overview of HBFetch (a) and the microarchitecture of its Migration Engine (b). Since every migration is queued in advance, the host captures each decode step once as a CUDA graph~\cite{cuda_graphs, vllm}, scheduling its commands with a single launch per step~\circled{A}. Within each layer, once a kernel writes the descriptors of the experts to be staged into the copy list (Section~\ref{sec:design_memory}), the host interface dispatches the queued \texttt{LAUNCH\_LIST} command, along with the address and payload of its semaphore (Listing~\ref{lst:methods}(b)), to the Migration Engine~\circled{B} without involving the host (\textbf{R2}, \textbf{R3}, Section~\ref{sec:software_APIs}). The Migration Engine then reads each expert from HBF and writes it to HBM without occupying the SMs or their MSHRs (\textbf{R1}, Section~\ref{sec:design_engine}). Once the migration is complete, the Migration Engine releases the semaphore by writing its payload to that address~\circled{C}. Finally, upon reaching the \texttt{EventWait} preceding the MoE kernel~\circled{D}, the host interface either acquires the semaphore and proceeds immediately, or suspends the stream until the Migration Engine releases it.

\begin{lstlisting}[float=t, label=lst:api,
    emph={cudaMallocHBF, hbfCopyEntry, hbfCopyList, hbfCopyListAsync},
    caption={APIs for HBF allocation and migration to HBM.}]
// Copy list: written to HBM by a kernel at runtime
struct hbfCopyEntry { void *src, *dst; size_t bytes; };
struct hbfCopyList  { uint32_t n; hbfCopyEntry e[]; };

// Allocate HBF: new
cudaMallocHBF(&w, bytes);

// Migrate from HBF (w) to HBM (buf)
fill_list<<<grid, block, 0, llm_stream>>>(list, w, buf);
cudaEventRecord(ready, llm_stream);
// Migration waits for its copy list
cudaStreamWaitEvent(mig_stream, ready);
hbfCopyListAsync(list, mig_stream);
cudaEventRecord(done, mig_stream);
// MoE kernel waits for the migration
cudaStreamWaitEvent(llm_stream, done);
\end{lstlisting}

\subsection{Expert Caching and Staging} \label{sec:design_memory}

\begin{table}[tb]
\centering
\footnotesize
\caption{Per-model allocation strategy across HBM \& HBF.}
\label{tab:budget}
\setlength{\tabcolsep}{2.5pt}
\begin{tabular}{@{}lccccc@{}}
\toprule
& \multicolumn{3}{c}{\textbf{\shortstack{HBM $\times$4\\(88~GiB)}}} & \textbf{\shortstack{HBF $\times$2\\(1024~GiB)}} & \textbf{\shortstack{Total $\times$6\\(1112~GiB)}} \\
\cmidrule(lr){2-4}\cmidrule(lr){5-5}\cmidrule(lr){6-6}
Model & Dense & KV Cache & \shortstack{Expert\\Cache} & Experts & (GiB) \\
\midrule
\shortstack[l]{MiniMax-M2.5\\(230B)} & \shortstack{8.4~GiB\\(9.5\%)} & \shortstack{46.7~GiB\\(53.1\%)\\192K tok.} & \shortstack{16~GiB\\(18.2\%)} & \shortstack{205.9~GiB\\(20.1\%)} & 261.0 \\
\addlinespace[2pt]
\shortstack[l]{GLM-4.7\\(355B)} & \shortstack{41.7~GiB\\(47.4\%)} & \shortstack{30.3~GiB\\(34.4\%)\\84K tok.} & \shortstack{16~GiB\\(18.2\%)} & \shortstack{625.8~GiB\\(61.1\%)} & 697.8 \\
\addlinespace[2pt]
\shortstack[l]{Qwen3.5\\(397B)} & \shortstack{31.4~GiB\\(35.7\%)} & \shortstack{7.6~GiB\\(8.6\%)\\256K tok.} & \shortstack{16~GiB\\(18.2\%)} & \shortstack{720.0~GiB\\(70.3\%)} & 759.0 \\
\bottomrule
\end{tabular}
\end{table}

Table~\ref{tab:budget} presents the allocation of each model across HBM and HBF. Since each model occupies 261.0~GiB to 759.0~GiB, including its KV cache at the largest context that fits in HBM (i.e., 84K tokens for GLM-4.7, below its native 198K), while the four HBM stacks of our 4:2 configuration provide only 88~GiB, the majority of each model must reside in HBF. However, because HBM provides higher bandwidth and lower latency than HBF, high performance favors a larger share of accesses served from HBM, making HBM a scarce but valuable resource. We therefore allocate data to HBM based on the likelihood of its access, enabling it to serve the majority of accesses despite holding only 7\% to 27\% of the footprint of each model. First, since the dense weights of a model (e.g., the embedding layer, LM head and routers) are accessed by every token, we allocate them in HBM, consuming 8.4~GiB to 41.7~GiB. Second, because the KV cache is both read and written by every token, while the limited write endurance of HBF restricts it to read-only data (Section~\ref{sec:bg_hbf}), we likewise allocate it in HBM. Notably, since Qwen3.5-397B contains the fewest total KV heads, it supports the largest context window across our evaluated models. Finally, as each token accesses at most 5\% of the experts of a model (Section~\ref{sec:bg_moe}), we allocate the experts in HBF and migrate them ahead of their use to an \textit{expert cache} in HBM. Since the KV cache and the expert cache share the capacity that remains after the dense weights, we allocate a 16~GiB expert cache to every model and reserve the rest for the KV cache, sweeping this split in Section~\ref{sec:eval_ablations}. As a result, the SMs read exclusively from HBM, despite the expert cache holding only a small fraction of the experts of each model.

Migrating data in memory transparently to software requires moving pages in the physical address space, incurring substantial overhead due to page table updates and TLB shootdowns~\cite{amit2017tlb}. While managing data movement in the virtual address space requires software to track the location of dynamically relocated data, recent LLM inference frameworks have already adopted efficient mechanisms to this end~\cite{sglang}. These frameworks rely on an \textit{expert cache}, a buffer of expert-sized entries that is shared by all MoE layers, along with a per-layer \textit{expert table} that translates each selected expert ID into an expert cache location. HBFetch borrows this organization, allocating the expert cache in HBM as the destination of every migration from HBF, enabling existing fused-MoE kernels to run unchanged. As a result, an expert migration updates only the contents of the expert cache and expert table, requiring no page table updates or TLB shootdowns. Additionally, since all aforementioned structures are allocated once per model at startup, this scheme requires no dynamic memory management by the host driver.

\begin{figure}[t]
    \centering
    \includegraphics[width=\columnwidth]{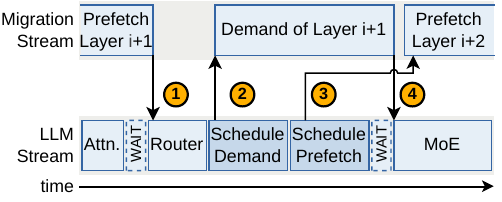}
    \caption{Execution of one decoder layer.}
    \label{fig:stream_timeline}
        \vspace{-6pt}

\end{figure}

Although the expert cache retains the most frequently accessed experts of the model, its limited size prevents it from guaranteeing that every activated expert is resident, resulting in occasional expert \textit{misses}. Since these missed experts are determined only once the router of the layer executes, yet must be resident in HBM by the execution of its subsequent MoE kernel, performing the migration on-demand exposes the majority of the migration latency to the critical path of execution. To mitigate this, in line with prior work~\cite{pregated_moe, adapmoe}, each layer $i$ computes its own router $i$ as well as the router $i+1$ as a single merged GEMM (Section~\ref{sec:bg_moe}), predicting the experts of layer $i+1$ with an average accuracy of 77\% to 85\% across all three models. Through this, the migration of these experts is able to begin while layer $i$ executes, eliminating the bulk of the migration latency from the critical path. As a result, the experts of each layer are staged by two migrations (Figure~\ref{fig:stream_timeline}). A \textit{prefetch migration} stages the predicted experts of layer $i+1$, while a \textit{demand migration} stages the selected experts of layer $i$ that were mispredicted and remain absent from the expert cache. Through expert prediction and early migration, only the 1.1 to 1.8 experts that a demand migration stages per layer on average (Section~\ref{sec:eval_results}) are migrated on the critical path of execution.

For each \textit{expert miss} (i.e., a demand or predicted expert that is absent from the expert cache), a kernel appends a descriptor to the corresponding copy list, whose source is the expert in HBF and whose destination is the least-accessed entry of the expert cache that the executing layer does not require. Since HBF statically retains a copy of every expert, the migration simply overwrites the expert cache entry, requiring no write-back to HBF. Moreover, since allocating migrated experts in the L2 cache would evict the blocks of the executing layer in favor of experts that are not yet in use, migration writes bypass the L2 cache, invalidating their sector upon an L2 hit and proceeding directly to HBM upon an L2 miss. Additionally, since L1 caches are flushed between consecutive kernels~\cite{accelsim, pan2026architectinggenerationasynchronousdistributed}, while the MoE kernel of a layer waits for its migrations to complete (Section~\ref{sec:software_APIs}), a kernel never reads a stale copy of an expert following a migration\footnote{As with \texttt{cudaMemcpyAsync}, we assume that the programmer does not otherwise access the destination of an ongoing migration.}.

\subsection{Device-Initiated Migration} \label{sec:software_APIs}

Through our proposed \texttt{LAUNCH\_LIST} method and its use of in-memory copy lists, HBFetch decouples the scheduling of a migration from the resolution of its descriptors at runtime. We expose this to the programmer through \texttt{hbfCopyListAsync} (Listing~\ref{lst:api}), which accepts a pointer to a copy list in virtual memory and a stream. Since these arguments are independent of the descriptors of the migration, the driver lowers each call to the methods of Listing~\ref{lst:methods}(b) in advance. Moreover, as copy lists are written by kernels at runtime, they are allocated in HBM through \texttt{cudaMalloc}, which we leave unchanged, while memory in HBF is allocated explicitly through \texttt{cudaMallocHBF}.

Since commands on a single stream execute in order, HBFetch relegates migration to a dedicated \textit{migration stream} to enable its execution in parallel with LLM inference (Figure~\ref{fig:stream_timeline}). Within each layer, the router first waits for the prefetch migration of the prior layer to complete~\circled{1}. Once the router selects the experts of the layer, the \textit{Schedule Demand} kernel determines the required yet uncached experts of the subsequent MoE kernel, populates the copy list and schedules the demand migration on the migration stream~\circled{2}. Similarly, the \textit{Schedule Prefetch} kernel determines the predicted yet uncached experts of the subsequent layer and schedules the prefetch migration defined by its copy list, which launches after the demand migration~\circled{3}. Finally, the MoE kernel waits for the demand migration~\circled{4} and executes alongside the prefetch migration.

While the migration stream executes migrations asynchronously to the \textit{LLM stream}, each migration depends on the kernel that populates its copy list, while the correctness of each MoE kernel depends on its experts being resident in the expert cache prior to its execution. HBFetch expresses both dependencies through existing CUDA events, using \texttt{cudaEventRecord} and \texttt{cudaStreamWaitEvent} to signal completion and dependency, respectively, which are implemented through the semaphores of the host interface (Section~\ref{sec:bg_submission}). We therefore implement the same semaphore handling in our Migration Engine, which writes the payload of its semaphore upon completing a migration, enabling the host interface to suspend the MoE kernel until its experts are resident. If a layer incurs no misses, its demand migration carries an empty copy list, completing promptly after it is scheduled.

\subsection{Latency-Tolerant Migration Engine} \label{sec:design_engine}

\begin{table}[t]
\centering
\scriptsize
\caption{Simulated system \& memory configuration.}
\label{tab:sim_config}
\setlength{\tabcolsep}{4pt}
\resizebox{\columnwidth}{!}{%
\begin{tabular}[t]{@{}lr@{}}
\toprule
\multicolumn{2}{@{}l@{}}{\textbf{\MakeUppercase{System}}} \\
\midrule
\multicolumn{2}{@{}l@{}}{\textit{GPU}} \\
\quad Model                & NVIDIA H200 \\
\quad Frequency            & 1.98~GHz \\
\quad SMs                  & 132 \\
\quad Shared Memory per SM & 228~KiB \\
\quad L2 Cache             & 34~MiB \\
\quad PCIe Bandwidth       & 64~GB/s \\
\quad DMA Programming Time & 25~$\mu$s \\
\midrule
\multicolumn{2}{@{}l@{}}{\textit{Migration Engine}} \\
\quad Block Table          & 1024 entries \\
\quad Block Size           & 4~KiB \\
\quad Reply Buffer         & 64~KiB \\
\quad Max Burst Length     & 256 col.\ cmds \\
\quad Burst Backlog        & 64 requests \\
\quad Bus Idle Trigger     & 8 DRAM cycles \\
\quad Max Request Age      & 10~$\mu$s \\
\bottomrule
\end{tabular}%
\hspace{1.5em}%
\begin{tabular}[t]{@{}lr@{}}
\toprule
\multicolumn{2}{@{}l@{}}{\textbf{\MakeUppercase{Memory}}} \\
\midrule
\multicolumn{2}{@{}l@{}}{\textit{HBM}} \\
\quad Capacity             & 88~GiB (4 stacks) \\
\quad Channels             & 64 \\
\quad Bandwidth per Stack  & 0.8~TB/s \\
\quad Queue per Channel    & 256 entries \\
\quad Expert Cache         & 16~GiB \\
\midrule
\multicolumn{2}{@{}l@{}}{\textit{HBF}} \\
\quad Capacity             & 1024~GiB (2 stacks) \\
\quad Channels             & 32 \\
\quad Bandwidth per Stack  & 0.43~TB/s \\
\quad Read Latency ($t_{\text{R}}$) & 4~$\mu$s \\
\quad Planes per Channel   & 26 \\
\quad Page Size            & 4~KiB \\
\quad Queue per Channel    & 2048 entries \\
\bottomrule
\end{tabular}%
}
\end{table}

As described in Section~\ref{sec:motivation}, sustaining the bandwidth of HBF requires tracking sufficient requests in flight to cover the data that HBF delivers within one $t_{\text{R}}$. For the two HBF stacks of our configuration, this amounts to 107K sectors, each of which would occupy an MSHR entry if issued by the SMs. To mitigate this cost, our Migration Engine relies on two design insights. First, we note that the granularity of an MSHR entry is constrained by the size of its cache block, i.e., a 32~B sector. Since the SMs never read HBF (Section~\ref{sec:design_memory}), we omit the L2 slices of the HBF channels, enabling the Migration Engine to track its requests at the granularity of 4~KiB blocks, in line with HBF's access granularity, requiring only $\mathrm{BW}_{\text{HBF}} \times t_{\text{R}} / 4~\text{KiB}$ tracked requests, reducing their number from 107K to 840. Second, we note that MSHRs rely on expensive CAM structures due to the fact that the SMs issue requests to the caches in arbitrary order, with each request requiring an associative search across all outstanding requests for both correctness and performance (Section~\ref{sec:bg_memory}). Conversely, since the Migration Engine has full control over its request stream, it requires no associative search to perform coalescing and request ordering. Instead, each request is tagged with the 10-bit index of its tracking entry, which its response returns\footnote{The same mechanism as AXI transaction IDs~\cite{arm_axi}.} and uses to directly look up the buffered destination of its HBM write. As a result, we introduce the \textit{block table}, a directly indexed SRAM that replaces the 107K CAM entries that MSHRs would require with 1024 entries, each holding the destination of its block and a progress counter (Table~\ref{tab:sim_config}), occupying only 8~KiB in total.

Figure~\ref{fig:design_overview}(b) presents the remaining structures of the Migration Engine, which serve three purposes. First, each copy list must be divided into blocks. Once a \texttt{LAUNCH\_LIST} command is received~\circled{1} and queued~\circled{2}, the \textit{copy-list fetcher} reads its descriptors from HBM~\circled{3}, each of which the \textit{block generator}~\circled{4} divides into 4~KiB blocks that are allocated an entry in the block table~\circled{6}. As with a CE, addresses are translated through the page tables of the issuing channel~\circled{5}, and since a block never crosses a page, only a single translation is required per page, regardless of the page size. Second, a migration must tolerate contention with SM requests. Since its writes to HBM may be deferred in their favor (Section~\ref{sec:design_interference}), responses are queued in a \textit{reply buffer}~\circled{7} ahead of their write to HBM~\circled{8}, with the Migration Engine stalling reads to HBF once the buffer is full. Finally, to detect the completion of a migration, the acknowledgment of each write decrements a counter of the outstanding writes of its command, with the \textit{completion unit}~\circled{9} releasing its semaphore once this counter reaches zero (Section~\ref{sec:software_APIs}).

\subsection{Interference-Aware Scheduling} \label{sec:design_interference}

Since the SMs read exclusively from HBM (Section~\ref{sec:design_memory}), the reads that the Migration Engine issues to HBF do not contend with the requests of the SMs. In contrast, every sector read from HBF is subsequently written to HBM, where the writes of the Migration Engine contend with the reads of the executing layer. While HBM leaves sufficient bandwidth idle to serve both (Section~\ref{sec:motivation}), we find that the interference between the two arises from how they are scheduled, rather than from a lack of bandwidth. HBFetch therefore schedules the two streams through the following three mechanisms.

\textbf{Separate Migration Queues.} Memory controllers select requests from a fixed-size scheduler window, favoring row hits to maximize channel utilization. When migration and SM requests are co-located in a shared FR-FCFS queue, lower-priority migration requests occupy a large portion of this window, leaving the scheduler fewer SM requests from which to find row hits and delaying the executing layer. Separating the two queues in each HBM channel prevents this, while also enabling each to be optimally tuned to the requirements of its own requests, with migration writes issued opportunistically as the SM queue leaves the channel idle.

\textbf{Row Bursts.} If SM requests were strictly prioritized, migration writes would drain only into the idle slots of each HBM channel. Since these slots are short and scattered, such an approach induces a large number of expensive read-write turnarounds. We therefore issue migration writes in bursts of up to 256 column commands, during which the reads of the SMs wait for the data bus, but may still open their rows in banks that the burst does not use. As a result, one turnaround is amortized over up to 256 writes, while the delay of an SM request is bounded by a single burst.

\textbf{Burst Trigger.} Since each burst delays SM requests, bursts must minimally impact the memory throughput of the SMs, while still progressing the migration before the next layer. We therefore begin a burst once a channel holds a backlog of 64 ready migration requests and its data bus has idled for 8 DRAM cycles, or once the oldest migration request exceeds a maximum age, preventing the final writes of each migration from being delayed indefinitely.

Through these mechanisms, HBFetch meets each requirement of Table~\ref{tab:prior_designs}, the cost of which we evaluate in Section~\ref{sec:evaluation}.

\section{Evaluation} \label{sec:evaluation}

\begin{figure}[t]
    \centering
    \includegraphics[width=\columnwidth]{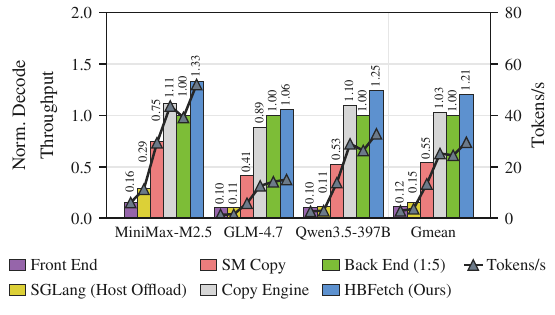}
    \caption{Decode throughput per model and system.}
    \label{fig:eval_throughput}
    \vspace{-6pt}
\end{figure}

\subsection{Methodology} \label{sec:methodology}

We evaluate our design using Accel-Sim~\cite{accelsim}, configured as an H200~\cite{H200}, validated against a real H200 to within 5\% on memory-intensive vLLM kernels and extended to model four HBM and two HBF stacks (Table~\ref{tab:sim_config}), each of which interfaces with the GPU directly (i.e., no daisy-chaining). We collect traces of MiniMax-M2.5, GLM-4.7 and Qwen3.5-397B executing on vLLM~\cite{vllm} at their native precision (FP8 for MiniMax-M2.5 and BF16 for GLM-4.7 and Qwen3.5-397B), and evaluate decode at a batch size of 1 and a context of 64K tokens, both of which we sweep in Section~\ref{sec:eval_results}. Unless otherwise stated, we assume a 16~GiB expert cache, the largest power-of-two capacity that leaves every model a context of 64K tokens (Table~\ref{tab:budget}), and derive its hit rate (24\% to 39\%) and the expert prediction accuracy (77\% to 85\%) from 128K tokens sampled across 32 English Wikipedia articles~\cite{wikipedia_dataset} covering geography, science, history and the arts, across which the two vary by at most 2.5 and 0.7 percentage points, respectively.

We compare our design against five baselines. Front-end prefetching through TMA and back-end prefetching following H3~\cite{H3} use a 1:5 HBM:HBF configuration, which Section~\ref{sec:motivation} identifies as the best realistic configuration of back-end prefetching (Figure~\ref{fig:hbm_hbf_split}), where back-end prefetching assumes that the base die of each HBF stack hides $t_{\text{R}}$ fully and delivers the sustained 0.43~TB/s of the stack. SM Copy and CE share our 4:2 HBM:HBF configuration, expert cache and predictor, migrating experts through copy kernels and through a CE with an assumed 25~$\mu$s host round trip (Figure~\ref{fig:host_rtt}), respectively, with the CE sharing the FR-FCFS queue of each HBM channel with the SMs. Finally, we measure expert offloading over PCIe on a real H200 using SGLang Paged Experts~\cite{sglang}, with its expert caches set automatically to 70-106~GiB by the SGLang runtime. Since back-end prefetching is the prevailing approach to integrating HBF~\cite{H3, FLINT} and the strongest approach from prior work that we evaluate, we report all throughput normalized to that of back-end prefetching at 1:5. In each sweep, this reference shares the batch size and context of the evaluated point and retains the default HBF parameters of Table~\ref{tab:sim_config}.

\subsection{Experimental Results} \label{sec:eval_results}

Figure~\ref{fig:eval_throughput} presents the decode throughput of each system across the three models (Section~\ref{sec:methodology}), normalized to that of back-end prefetching (bars), along with its absolute throughput in tokens per second (line). We first observe that front-end prefetching achieves a geometric mean of only 0.12$\times$ the throughput of back-end prefetching, since the SMs read HBF directly, exposing its high latency to the SM memory tracking structures, which severely limits memory throughput. Interestingly, SGLang, our host offloading baseline, performs on par with front-end prefetching, achieving 0.15$\times$ the throughput of back-end prefetching despite migrating experts from host memory over a 128~GB/s bidirectional PCIe link (64~GB/s read bandwidth), or 34$\times$ less bandwidth than the five HBF stacks of front-end prefetching. The exception is MiniMax-M2.5, whose skewed expert reuse reduces migration traffic, raising the throughput of SGLang to 0.29$\times$. In contrast, SM Copy shares our 4:2 HBM:HBF configuration, but migrates experts through the SMs rather than through our Migration Engine. As a result, its copy kernels remain exposed to the same tracking structures, limiting it to 0.55$\times$ the throughput of back-end prefetching. However, since the KV cache and other performance-critical data reside in HBM following our allocation policy (Section~\ref{sec:design_memory}), SM Copy still outperforms front-end prefetching by 4.64$\times$. Overall, we find that integrating high-capacity, high-bandwidth memory into the GPU provides little benefit if its latency is exposed to the SMs.

\begin{figure}[t]
    \centering
    \includegraphics[width=\columnwidth]{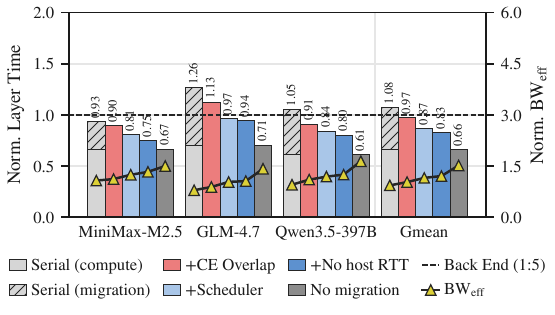}
    \caption{Layer time (bars) and effective bandwidth (lines) per scheduling approach.}
    \label{fig:eval_interference}
        \vspace{-6pt}

\end{figure}

In contrast, both back-end prefetching and CE effectively hide HBF latency from the SMs, with CE achieving a geometric mean of 1.03$\times$ the throughput of back-end prefetching. However, back-end prefetching remains limited by the two effects of Figure~\ref{fig:hbm_hbf_split}. First, the lower bandwidth of HBF relative to HBM degrades throughput due to the low arithmetic intensity of LLM execution. Second, the capacity imbalance of HBM and HBF in the 1:5 configuration of back-end prefetching results in a disproportionately small number of requests served from HBM, as the majority of data is allocated on the larger HBF stacks. Meanwhile, CE migrates data similarly to HBFetch, but incurs a 25~$\mu$s host round trip before each data-dependent migration, equivalent to 3\% to 8\% of a decoder layer, delaying both the start of each prefetch migration and the start of computation upon a demand miss. Coupled with the interference of its migration requests with SM requests, which we break down in Figure~\ref{fig:eval_interference}, CE gains little over back-end prefetching on average despite its higher maximum theoretical bandwidth. CE outperforms back-end prefetching by 1.10$\times$ to 1.11$\times$ on MiniMax-M2.5 and Qwen3.5-397B, but achieves only 0.89$\times$ on GLM-4.7, which migrates the most experts per layer and thus experiences the most interference.

Finally, our design recovers the performance lost by CE, improving decode throughput by a geometric mean of 1.21$\times$ over back-end prefetching, 1.17$\times$ over CE and 7.96$\times$ over SGLang. This is largely due to two features of our design. First, since migrations are triggered on the GPU, each migration begins as soon as its experts are known, maximizing the bandwidth slack available to it. Second, our interference-aware scheduler prevents migration from slowing the executing layer, as we break down in Figure~\ref{fig:eval_interference}.

\begin{table}[h]
\centering
\footnotesize
\setlength{\tabcolsep}{4pt}
\caption{HBM commands per decoder layer, in millions.}
\label{tab:dram_commands}
\begin{tabular}{@{}llccc@{}}
\toprule
 & & \multicolumn{2}{c}{\textbf{ACT+PRE}} & \\
\cmidrule(lr){3-4}
\textbf{Model} & \textbf{System} & SM & Mig. & \textbf{Turn.} \\
\midrule
\multirow{3}{*}{MiniMax-M2.5}  & 4:2 (no mig.)    & 1.80 & 0.00 & 0.000 \\
                               & HBFetch w/o sched. & 1.94 & 0.43 & 0.063 \\
                               & HBFetch & 1.82 & 0.25 & 0.021 \\
\midrule
\multirow{3}{*}{GLM-4.7}       & 4:2 (no mig.)    & 4.84 & 0.00 & 0.000 \\
                               & HBFetch w/o sched. & 5.39 & 1.64 & 0.289 \\
                               & HBFetch & 4.96 & 1.05 & 0.082 \\
\midrule
\multirow{3}{*}{Qwen3.5-397B}  & 4:2 (no mig.)    & 1.26 & 0.00 & 0.002 \\
                               & HBFetch w/o sched. & 1.55 & 0.87 & 0.128 \\
                               & HBFetch & 1.29 & 0.44 & 0.023 \\
\bottomrule
\end{tabular}

\end{table}

\begin{figure*}[t]
    \begin{minipage}[t]{\columnwidth}
        \centering
        \includegraphics[width=\columnwidth]{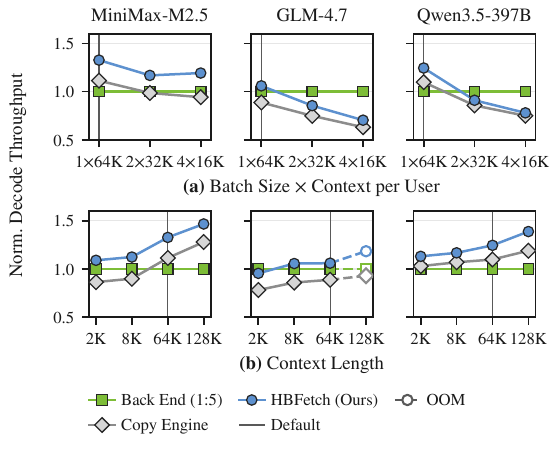}
        \caption{Decode throughput versus batch size and context.}
        \label{fig:eval_batch_context}
    \end{minipage}\hfill
    \begin{minipage}[t]{\columnwidth}
        \centering
        \includegraphics[width=\columnwidth]{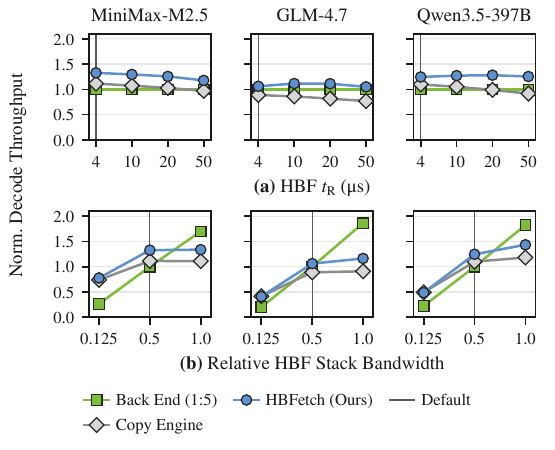}
        \caption{Throughput across HBF $t_{\text{R}}$ and bandwidth.}
        \label{fig:abl_hbf_specs}
    \end{minipage}
    \vspace{-6pt}
\end{figure*}

Figure~\ref{fig:eval_interference} breaks down the performance of our low-interference, host-free data migration by incrementally enabling one feature of the design per measurement. Since 24\% to 39\% of the experts that each token activates already reside in the expert cache, each token migrates only 1.1 to 1.8 experts per layer through demand migrations (16~MiB to 49~MiB), along with 5.0 to 7.1 predicted experts through prefetch migrations (67~MiB to 276~MiB). We draw three observations from this experiment. First, overlapping the migration with computation (+CE Overlap) using a host-programmed CE eliminates only a geometric mean of 25\% of the cost of serial migration, reducing layer time from 1.08$\times$ to 0.97$\times$ that of back-end prefetching. Second, our interference-aware scheduler (+Scheduler) further reduces layer time to 0.87$\times$, which, as Table~\ref{tab:dram_commands} shows, is largely a result of fewer read-write turnarounds and the restored row locality of SM requests, since the two streams no longer share a scheduling window. Finally, removing the host round trip (+No host RTT) reduces layer time to 0.83$\times$, or 23\% and 15\% lower than serial migration and CE, respectively, indicating that HBFetch effectively mitigates the constraints of HBF-to-HBM migration.

Table~\ref{tab:dram_commands} shows that our scheduler keeps the row activations and precharges of the SMs within 3\% of those without migration, compared to up to 23\% more without scheduling, while reducing those of the migration by 1.57$\times$ to 1.98$\times$ and the read-write turnarounds by 2.98$\times$ to 5.55$\times$.

Figure~\ref{fig:eval_batch_context}(a) sweeps the batch size at a fixed total context of 64K tokens. Since each user in a batch routes its tokens to its own experts, increasing the batch size raises the number of distinct experts activated in each layer, increasing the size of both the prefetch and demand migrations of middle-end approaches. In contrast, since back-end prefetching reads experts from HBF in place, a larger set of activated experts only prolongs the execution of each layer without incurring any migration. As a result, the advantage of middle-end approaches over back-end prefetching narrows as the batch size grows, with our design outperforming CE by 1.04$\times$ to 1.27$\times$ at every batch size. Therefore, back-end prefetching outperforms our design on GLM-4.7 and Qwen3.5-397B, which require the most migration, by 1.17$\times$ and 1.10$\times$ at a batch of 2 and by 1.42$\times$ and 1.28$\times$ at a batch of 4, respectively, while our design still outperforms back-end prefetching by 1.17$\times$ to 1.33$\times$ at every batch size on MiniMax-M2.5, whose experts are the smallest of the three models.

Figure~\ref{fig:eval_batch_context}(b) instead sweeps the context of a single user from 2K to 128K tokens. Since our allocation policy keeps the KV cache in HBM (Section~\ref{sec:design_memory}), while back-end prefetching places the majority of the KV cache on the HBF stacks of its 1:5 configuration, the advantage of middle-end approaches widens with the context, with our design achieving 0.96$\times$ to 1.13$\times$ the throughput of back-end prefetching at 2K tokens and 1.18$\times$ to 1.47$\times$ at 128K tokens, while CE achieves 0.78$\times$ to 1.03$\times$ at 2K and 0.93$\times$ to 1.28$\times$ at 128K.

\subsection{Ablations} \label{sec:eval_ablations}

We note that the performance of HBF under the OCP specification is subject to change, given potential research innovation or manufacturing challenges. To this end, Figure~\ref{fig:abl_hbf_specs} compares our design to our baselines under a range of HBF latencies and bandwidths. For the latency sweep, in which we scale the number of planes and block table entries with $t_{\text{R}}$ to hold bandwidth fixed, we make two observations. First, since every design stages HBF data in a higher-performing memory prior to its access, either in the SRAM of the HBF base die (back-end prefetching) or in HBM (CE and our design), no design exhibits a severe drop in throughput at any latency. Second, while the throughput of back-end prefetching remains constant, that of our design drops by at most 11\% from 4~$\mu$s to 50~$\mu$s, compared to 13\% to 17\% for CE, since a demand miss exposes $t_{\text{R}}$ to the critical path, as there is minimal computation between the router and its MoE layer to hide it. Nonetheless, our design outperforms all alternatives by 1.05$\times$ to 1.28$\times$ across all latencies.

For the bandwidth sweep, we find that our design performs best at HBF bandwidths that are high enough to migrate experts to HBM quickly, but low enough that migrating to HBM still offers sufficient upside to justify the cost of migration. At an HBF bandwidth of 0.125$\times$ that of HBM, for instance, the two HBF stacks deliver only 197~GB/s, which results in migration durations of 444~$\mu$s to 1737~$\mu$s, or 1.62$\times$ to 3.22$\times$ the execution time of a layer without migration. As a result, this inefficiency in migration far outweighs the benefits of reducing interference and eliminating the host round trip, and our design performs on par with CE, while still outperforming back-end prefetching by 2.03$\times$ to 2.96$\times$. At 1.0$\times$, the host round trip and interference once again dominate the cost of migration, and our design outperforms CE by 1.21$\times$ to 1.28$\times$. However, both designs are outperformed by back-end prefetching, by 1.27$\times$ to 1.60$\times$ in the case of our design, as its SMs read experts at the bandwidth of HBM without incurring any migration.

\begin{figure}[t]
    \centering
    \includegraphics[width=\columnwidth]{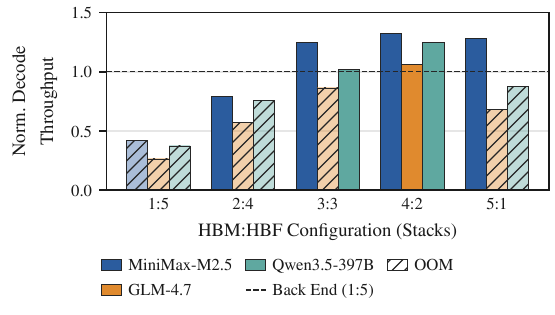}
    \caption{Throughput across HBM:HBF configurations.}
    \label{fig:abl_stack_config}
    \vspace{-6pt}
\end{figure}

With a fixed 16~GiB expert cache in every configuration, Figure~\ref{fig:abl_stack_config} establishes that 4:2 is the best HBM:HBF configuration that fits all three models. Configurations with fewer HBM stacks are limited by HBM bandwidth, as each removed HBM stack lowers both the bandwidth available to the SMs and the write bandwidth available to the Migration Engine. As a result, a 3:3 configuration reduces throughput by 1.06$\times$ to 1.23$\times$ relative to 4:2. Conversely, a 5:1 configuration is limited by HBF bandwidth, as its single HBF stack halves the read bandwidth available to the migration, reducing throughput by 1.04$\times$ to 1.55$\times$ relative to 4:2, while its 622~GiB additionally cannot hold GLM-4.7 or Qwen3.5-397B.

\begin{figure}[t]
    \centering
    \includegraphics[width=\columnwidth]{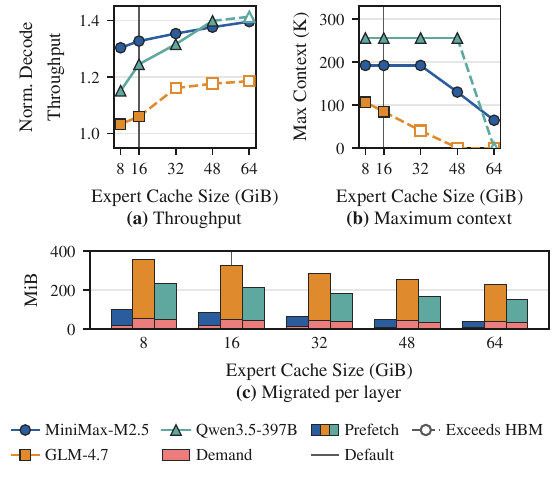}
    \caption{Throughput, max context and migration versus expert cache size.}
    \label{fig:abl_cache_size}
        \vspace{-6pt}

\end{figure}

Figure~\ref{fig:abl_cache_size} demonstrates the sensitivity of our design to the size of the expert cache, establishing that increasing the expert cache from 8~GiB to the largest size that supports a 64K context improves throughput by 1.03$\times$ to 1.21$\times$ (Figure~\ref{fig:abl_cache_size}(a)), since fewer experts must be migrated per layer, reducing the data migrated per layer by 9\% to 61\% (Figure~\ref{fig:abl_cache_size}(c)). Namely, since MiniMax-M2.5 and Qwen3.5-397B support contexts of at most 192K and 256K tokens, respectively, their expert caches can be increased to 32~GiB and 48~GiB without reducing their maximum context (Figure~\ref{fig:abl_cache_size}(b)). Beyond this point, the expert cache instead competes with the KV cache for HBM capacity, such that a 64~GiB expert cache improves the throughput of MiniMax-M2.5 by an additional 3\%, while reducing its maximum context from 192K to 64K tokens. Meanwhile, since the dense weights of GLM-4.7 occupy 41.7~GiB of HBM, any increase in the size of its expert cache reduces its maximum context, from 107K tokens with an 8~GiB cache to 40K tokens with a 32~GiB cache.

\section{Related Work} \label{sec:related}

\textbf{Expert Offloading:} Prior work runs large MoE-based LLMs on memory-constrained GPUs by offloading model parameters to host DRAM or SSD over PCIe. Eliseev and Mazur~\cite{mixtral_offloading} speculatively execute the router to predict expert activation, overlapping the migration of experts with the current layer's execution, while Pre-Gated MoE~\cite{pregated_moe} modifies the model architecture such that the expert routing for layer$_{i+1}$ occurs at layer$_{i}$, eliminating incorrect predictions. AdapMoE~\cite{adapmoe} and Apex-MoE~\cite{moeapex} instead reduce communication volume by tuning the number of activated experts or replacing low-importance experts with low-precision versions. HBFetch shares the prediction-driven staging insight of prior work, but migrates experts from in-package HBF to HBM without involving the host.

\textbf{HBF Integration in GPUs:} Ma and Patterson~\cite{Ma_2026} position HBF as a promising direction for scaling LLM inference, identifying its high read latency and low write endurance as its primary challenges. Atassi et al.~\cite{CAL} demonstrate that naive integration of HBF incurs significant overhead due to its latency, along with the feasibility of migration between HBF and HBM. H3~\cite{H3} integrates HBM and HBF through daisy-chained die-to-die (D2D) links, prefetching HBF content into latency-hiding buffers while placing write-intensive structures in HBM, and FLINT~\cite{FLINT} builds on this architecture by managing HBF's large access granularity through its built-in page buffer and cache. Finally, HyPAIC~\cite{HyPAIC} pairs HBF with LPDDR, serving model weights directly from HBF through latency-hiding buffers that its runtime prefills from expert predictions.

\textbf{GPU Data Movement Engines:} GPUDirect Async~\cite{gpudirect_async} and IBGDA~\cite{ibgda} enable GPUs to access NICs without host involvement through MMIO-based device doorbells and on-GPU command queues, which BaM~\cite{bam} extends to fine-grained accesses to NVMe devices, relying on the DMA engines of the SSD to perform the data movement. In contrast, T3~\cite{t3} triggers on-device DMA engines without the host to overlap collective communication with computation, but requires that the addresses of each DMA request be fixed in advance, whereas HBFetch assumes that the addresses themselves are data dependent.

\section{Conclusion} \label{sec:conclusion}

In this work, we study the integration of HBF into GPU memory systems for MoE inference, finding that front-end prefetching is unable to track sufficient requests in flight to cover HBF's latency, while back-end prefetching serves the majority of bytes from lower-bandwidth HBF stacks. To this end, we propose HBFetch, a heterogeneous memory architecture that stages the experts selected at runtime in HBM shortly before their use, without involving the host or interfering with the executing layer. HBFetch improves decode throughput by a geometric mean of 1.21$\times$ over back-end prefetching, 1.17$\times$ over a naive copy engine and 7.96$\times$ over expert offloading over PCIe, enabling a single GPU to serve models that require up to 5.8$\times$ the HBM capacity of an H200.

\section*{Acknowledgements}
\ifarxiv
This work was funded by the Advanced Research + Invention Agency (ARIA) through project code NACB-PR01-P04.
\fi
Generative AI tools assisted with text editing and plotting scripts; all ideas and results are the authors' own.

\clearpage  %
\balance
\bibliographystyle{ACM-Reference-Format}
\bibliography{refs}

\end{document}